\documentclass[twocolumn,superscriptaddress,aps,preprintnumbers,amsmath,amssymb,prl,nofootinbib]{revtex4-2}

\usepackage[english]{babel}
\usepackage[hidelinks]{hyperref}
\usepackage{amsfonts}
\usepackage{bm}
\usepackage{graphicx}
\usepackage{color}
\usepackage{xcolor}
\usepackage{comment}
\usepackage[T1]{fontenc}
\usepackage{fontawesome5}
\usepackage{enumitem}

\definecolor{zima_blue}{HTML}{1393C1}
\hypersetup{setpagesize=false,bookmarksnumbered=true,bookmarksopen=true,colorlinks=true,linkcolor=zima_blue,urlcolor=zima_blue,citecolor=zima_blue,linktocpage=false}

\newcommand{\be}{\begin{equation}}
\newcommand{\ee}{\end{equation}}
\newcommand{\bea}{\begin{equation}\begin{aligned}}
\newcommand{\eea}{\end{aligned}\end{equation}}
\newcommand{\td}{{\rm d}}
\newcommand{\avg}[1]{\langle #1\rangle_L}

\begin{document}

\title{Bubble Walls Revive Primordial Black Holes from Supercooled Phase Transitions}

\author{Yann Gouttenoire}
\email{yann.gouttenoire@iap.fr}
\affiliation{Institut d'Astrophysique de Paris (IAP), CNRS, Sorbonne Universit\'e, FR-75014, France}

\author{Marek Lewicki}
\email{marek.lewicki@fuw.edu.pl}
\affiliation{International Institute for Particle Astrophysics of the Polish Academy of Sciences, ul. Rektorska 4, 00-614, Warsaw, Poland}
\affiliation{Faculty of Physics, University of Warsaw, ul. Pasteura 5, 02-093 Warsaw, Poland}

\author{Piotr Toczek}
\email{piotr.toczek@fuw.edu.pl}
\affiliation{Faculty of Physics, University of Warsaw, ul. Pasteura 5, 02-093 Warsaw, Poland}

\author{Ville Vaskonen}
\email{ville.vaskonen@kbfi.ee}
\affiliation{Keemilise ja bioloogilise f\"u\"usika instituut, R\"avala pst. 10, 10143 Tallinn, Estonia}

\begin{abstract}
We show that strongly supercooled first-order phase transitions efficiently form primordial black holes (PBHs), contrary to recent results. The difference comes from the bubble walls, which carry the released vacuum energy into the regions that are still in the false vacuum and source the metric perturbations. Bracketing the fate of the walls after they collide between free streaming and instant thermalisation, we find that PBHs exceed the dark matter abundance for $\beta/H_\star\lesssim5$--$8$ around the electroweak scale.
\end{abstract}

\maketitle

\vspace{4pt}\noindent{\textbf{Introduction.}}
Strongly supercooled first-order phase transitions (FOPTs) arise naturally in nearly conformal extensions of the Standard Model~\cite{Witten:1980ez,Creminelli:2001th,Randall:2006py,Nardini:2007me,Konstandin:2011dr,Jinno:2016knw,Marzola:2017jzl,Iso:2017uuu,vonHarling:2017yew,Bruggisser:2018mrt,Hambye:2018qjv,Prokopec:2018tnq,Marzo:2018nov,Baratella:2018pxi,Baldes:2020kam,Ellis:2020nnr,Kierkla:2022odc,Lewicki:2024sfw}. The false-vacuum energy dominates the Universe until bubbles of true vacuum nucleate, expand at nearly the speed of light and reheat the plasma~\cite{Guth:1981uk,Bodeker:2009qy,Bodeker:2017cim,Ellis:2019oqb,Gouttenoire:2021kjv}. Such transitions are loud sources of gravitational waves, and a candidate for the nanohertz background observed by pulsar timing arrays (PTAs)~\cite{NANOGrav:2023gor,NANOGrav:2023hvm,EPTA:2023fyk, Reardon:2023gzh,Xu:2023wog,Gouttenoire:2023bqy,Ellis:2023oxs,Salvio:2023blb}.

Primordial black holes (PBHs)~\cite{Carr:2026hot} may also form in these transitions, from bubble collisions~\cite{Hawking:1982ga,Jung:2021mku}, from particles trapped by the walls~\cite{Baker:2021nyl,Kawana:2021tde,Lewicki:2023mik}, or, without any further ingredient, from the statistical fluctuations of bubble nucleation. In this last mechanism, widely studied in recent years~\cite{Liu:2021svg,Hashino:2021qoq,Shao:2022oqw,He:2022amv,Hashino:2022tcs,Kawana:2022olo,Lewicki:2023ioy,Gouttenoire:2023naa,Salvio:2023ynn,Baldes:2023rqv,Banerjee:2023qya,Gouttenoire:2023pxh,Salvio:2023blb,Conaci:2024tlc,Borah:2024lml,Lewicki:2024ghw,Balaji:2024rvo,Flores:2024lng,Kanemura:2024pae,Cai:2024nln,Florentino:2024kkf,Goncalves:2024vkj,Banerjee:2024cwv,Lewicki:2024sfw,Wu:2024lrp,Hashino:2025fse,Ghoshal:2025dmi,Zou:2025sow,Franciolini:2025ztf,Khalil:2025ltu,Balaji:2025tun,Kierkla:2025vwp,Zhang:2025kbu,Dent:2025bwo,Huang:2025hos,Banerjee:2025qji,Wang:2026zvz,Ning:2026nfs,Ai:2026zrs,Hao:2026jdp,Banerjee:2026tgr,Dutta:2026pbm,Ghosh:2026gmp,Li:2026hef}, some regions of about the size of the Hubble horizon at the transition stay in the false vacuum longer than others, with fewer bubbles nucleating inside them or arriving from outside. In the simplest picture, the vacuum energy of such a late patch survives longer while the radiation around it redshifts, so the patch becomes overdense and may collapse into a PBH when it re-enters the horizon.

Already in the early 1980s, it was shown that false-vacuum domains trapped between true-vacuum bubbles can become black holes~\cite{Sato:1981bf,Kodama:1981gu}, and their abundance was estimated from percolation statistics~\cite{Kodama:1982sf}. More recently, the hoop conjecture was applied to a false-vacuum domain enclosed by bubble walls~\cite{Lewicki:2023ioy}, while other estimates, starting with Ref.~\cite{Liu:2021svg}, evolve each late patch as a separate homogeneous universe and require its density contrast to exceed a threshold at horizon re-entry~\cite{Kawana:2022olo,Gouttenoire:2023naa,Baldes:2023rqv}. These estimates only accounted for fluctuations in the time at which the first bubble appears in a patch. Ref.~\cite{Lewicki:2024ghw} extended them to the nucleation times and positions of an arbitrary number of bubbles, using Poisson statistics and developing the first version of the \texttt{deltaPT} code. All of these predict high PBH abundances for slow transitions.

Ref.~\cite{Franciolini:2025ztf} then pointed out that following each patch as a separate homogeneous universe amounts, on super-Hubble scales, to working in the spatially flat gauge. At horizon crossing, the density contrast in this gauge is about ten times larger than in the comoving gauge, in which collapse thresholds are calibrated. Working in the comoving gauge, they found that slow FOPTs do not appear to yield any PBHs. An independent gauge-invariant analysis~\cite{Wang:2026zvz} reached the same conclusion, and a lattice simulation found horizon-scale perturbations far below threshold~\cite{Li:2026hef}. Refs.~\cite{Ai:2026zrs,Banerjee:2026tgr} instead argued that PBHs could still form if reheating is slow, so that an early matter era follows the transition, although Ref.~\cite{Mansour:2026sdx} finds that the relativistic scalar field left behind by the bubble collisions delays such an era. None of these semi-analytic studies follows the energy that the bubble walls carry from one patch to the next, and the lattice simulation, which includes the walls, cannot reach the rare late patches.

In this \textit{Letter}, we improve the calculation in three ways, with details in the companion paper~\cite{Gouttenoire:2026xxx}. i)~We evolve averages over balls in real space, instead of identifying them with a single Fourier mode, so that the density in a ball changes through a flux across its boundary. ii)~We include the bubble walls, which carry the released vacuum energy across that boundary at the speed of light and source the Einstein equations through their energy, momentum and anisotropic stress, whereas previous semi-analytic calculations treated the vacuum energy as released in place. iii)~We test collapse for each patch on the scale where it is most compact, against a threshold set by its own profile~\cite{Musco:2018rwt,Escriva:2019phb,Musco:2020jjb}, instead of one scale and one threshold for all patches. We find that slow FOPTs are efficient PBH factories after all.

\begin{figure}
\centering
\includegraphics[width=0.48\textwidth]{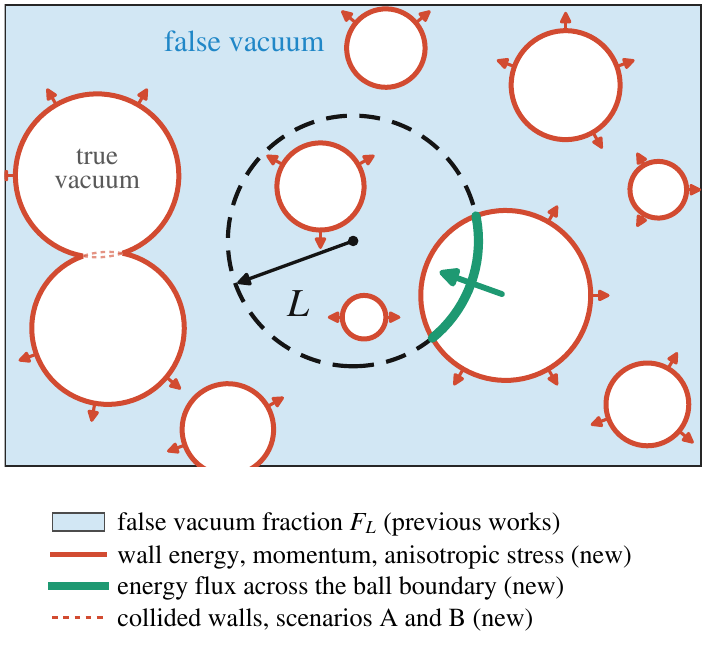}
\caption{Coarse-graining one nucleation history. Bubbles of true vacuum (white) expand at the speed of light in the false vacuum (blue), and their walls (red) carry the released vacuum energy. Collided walls continue as fragments (dashed). We average over a comoving ball $\mathcal{D}_L$ of radius $L$ (black), whose density changes through the walls that cross its boundary (green).}
\label{fig:ball}
\end{figure}

\vspace{4pt}\noindent{\textbf{Bubbles as a source of curvature.}}
We take the bubble nucleation rate per unit physical volume
\be \label{eq:Gamma}
    \Gamma(t) = H_\star^4\, e^{\beta t} ,
\ee
where $H_\star$ is the Hubble rate at $t=0$, when about one bubble nucleates per Hubble volume and Hubble time, and $\beta^{-1}$ characterizes the duration of the transition. We use the conformal time $\eta$, with $'\equiv\td/\td\eta$, the scale factor $a$ and the conformal Hubble parameter $\mathcal{H}\equiv a'/a$. In the supercooled regime, the walls run away to the speed of light~\cite{Guth:1981uk,Bodeker:2009qy,Bodeker:2017cim,Ellis:2019oqb,Gouttenoire:2021kjv}, so that a bubble nucleated at $\eta_j$ has comoving radius $R_j\simeq\eta-\eta_j$. In the thin-wall limit, $N$ bubbles nucleated at $\vec x_j$ have the stress-energy tensor~\cite{Megevand:2023nin,Megevand:2025bip,Gouttenoire:2026xxx}
\bea \label{eq:Tmunu}
    &T_\mu^{\ \nu}(\vec x) = -\Delta V\,\delta_\mu^{\ \nu}\prod_{j=1}^{N}\Theta\big(|\vec x-\vec x_j|-R_j\big)\\
    &\quad - \sum_{j=1}^{N}\frac{\sigma}{a\gamma_j}\big(\delta_\mu^{\ \nu}-n^{(j)}_\mu n_{(j)}^{\nu}\big)\,\delta_D\big(R_j-|\vec x-\vec x_j|\big),
\eea
with $\Delta V$ the vacuum energy released, $\sigma$ the wall tension, $\gamma_j$ the Lorentz factor of wall $j$ and $n_{(j)}^\mu=(\gamma_j/a)(R_j',\hat n_j)$ its outward normal. The first term is the vacuum energy outside all bubbles, and the second term is the sum of thin shells. 

In~\cite{Gouttenoire:2026xxx}, we developed cosmological perturbation theory for the $N$-bubble system by decomposing the stress-energy tensor~\eqref{eq:Tmunu} as an imperfect fluid and averaging over a comoving ball $\mathcal{D}_L$ of radius $L$ (Fig.~\ref{fig:ball}).\footnote{Previous calculations identify the $\mathcal{D}_L$ average of the density contrast with its Fourier mode $\avg{\delta}\simeq\tilde\delta_k/V_L$ at $k=L^{-1}$~\cite{Lewicki:2024ghw,Lewicki:2024sfw,Franciolini:2025ztf}. We instead evolve the averages in real space, where the collapse criterion is defined.} The energy density averaged over the ball splits into a part that scales as vacuum energy and a part that scales as radiation,
\bea \label{eq:rhoL}
    \avg{\rho_V}&=\Delta V\,F_L\,,\qquad F_L\simeq\prod_j\left(1-\frac{V_j^{(L)}}{V_L}\right) \,, \\
    \avg{\rho_R}&=\sum_j\frac{\sigma\gamma_jA_j^{(L)}}{aV_L} \,,
\eea
with $F_L$ the false-vacuum fraction of the ball, and $V_j^{(L)}$ and $A_j^{(L)}$ the volume and wall area of bubble $j$ inside it~\cite{Lewicki:2024ghw}. In the limit $L\to\infty$, the averaged quantities reduce to the background quantities, with $\bar\rho=\bar\rho_R+\bar\rho_V$, where $\bar\rho_V=\Delta V\bar F$ and $\bar F$ is the global false-vacuum fraction~\cite{Guth:1981uk}, which obey
\be \label{eq:background}
    3M_{\rm P}^2\mathcal{H}^2 = a^2\bar\rho \,, \qquad \bar\rho_R' + 4\mathcal{H}\bar\rho_R = -\bar\rho_V' \,.
\ee
At finite $L$, the nucleation history differs from patch to patch, and its deviation from the average sources the perturbations. The comoving Hubble rate reaches a maximum $\mathcal{H}_{\max}$ during the transition, so only balls with $L\mathcal{H}_{\max}>1$ leave the horizon and re-enter it later.

We write the metric in the Newtonian gauge,
\be \label{eq:metric}
    \td s^2=a^2\left[-(1+2\Phi)\,\td\eta^2+(1-2\Psi)\,\td\vec x^{\,2}\right],
\ee
and expand the averaged Einstein equations, $\avg{G_\mu^{\ \nu}} = M_{\rm P}^{-2} \avg{T_\mu^{\ \nu}}$, to linear order. Their $0i$ component, traceless $ij$ component, and $00$ component combined with the $0i$ one, give~\cite{Gouttenoire:2026xxx}
\bea \label{eq:Einstein}
    (0i):&\quad \avg{\Psi}'+\mathcal{H}\avg{\Phi} = -\frac{a^2}{2M_{\rm P}^2}\avg{q} \,, \\
    (i\neq j):&\quad \avg{\Psi}-\avg{\Phi} = 3(1+w)\avg{\Pi} \,, \\
    (00):&\quad \avg{\nabla^2\Psi} = \frac{3}{2}\mathcal{H}^2\avg{\delta^{(C)}} \,,
\eea
where $w\equiv\bar p/\bar\rho$ is the background equation-of-state parameter, $\avg{q}\equiv(\bar\rho+\bar p)\avg{v}/\mathcal{H}$ is the momentum density with the dimensionless velocity potential $v$ and $\delta^{(C)}$ the density contrast in the comoving gauge, where the collapse thresholds are calibrated~\cite{Musco:2018rwt,Franciolini:2025ztf}. The anisotropic stress $\Pi$ of the walls splits the two Bardeen potentials. The $0$ component of energy-momentum conservation, $\nabla_\mu T^{\mu\nu}=0$, gives the continuity equation
\be \label{eq:continuity}
    \avg{\delta^{(C)}}'-3w\mathcal{H}\avg{\delta^{(C)}}=\frac{1+w}{\mathcal{H}}\Big[2\avg{\nabla^2\Pi}-\avg{\nabla^2 v}\Big].
\ee

\begin{figure}
\centering
\includegraphics[width=0.48\textwidth]{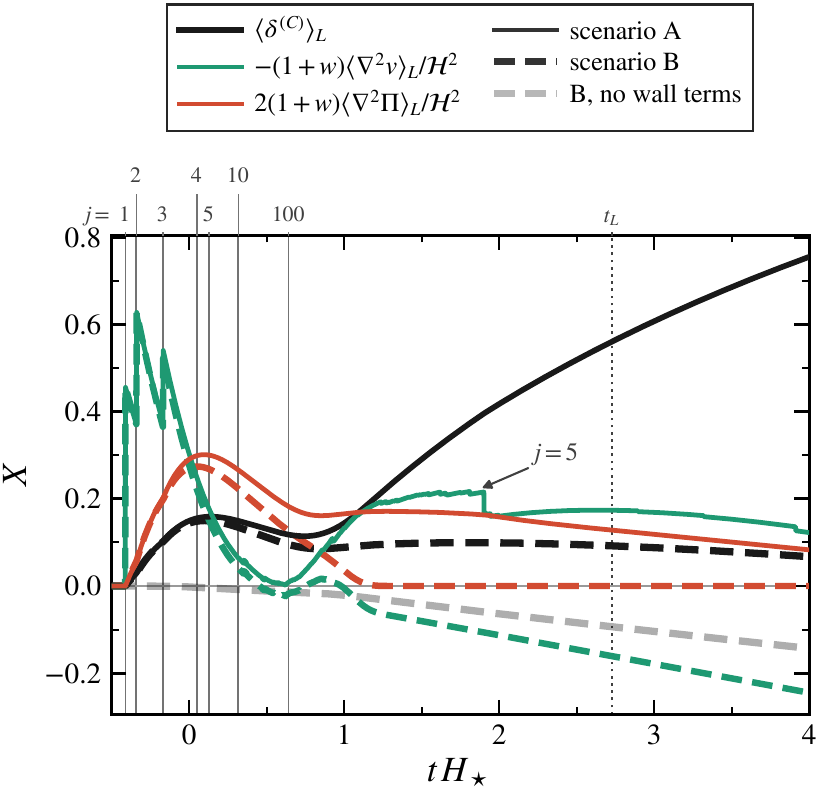}
\caption{Comoving density contrast and its two sources in Eq.~\eqref{eq:continuity}, the energy flux across $\partial\mathcal D_L$ (green in Fig.~\ref{fig:ball}), positive inward, and the anisotropic stress of the walls (red), for one nucleation history at $\beta/H_\star=5$ and $L=1.9/\mathcal H_{\max}$. Thin lines mark the arrival of the walls $j=1$, $2$, $3$, $4$, $5$, $10$ and $100$, ranked by arrival, and the dotted line the horizon crossing $t_L$ of the ball. The flux jumps when a wall crosses $\partial\mathcal D_L$, inward for $j=1$, $2$ and $3$, outward for the fragments of $j=5$ in scenario~A (arrow). The faint dashed line is $\avg{\delta^{(C)}}$ of the same history in scenario~B without the wall terms, as for the faint lines of Fig.~\ref{fig:survival}.}
\label{fig:perturbations}
\end{figure}

By Gauss's theorem, $\avg{\nabla^2 v}$ can be expressed as a flux through the boundary $\partial\mathcal{D}_L$. Since the velocity potential is constant on each side of a wall, its gradient is localized on the walls, and only walls crossing the boundary contribute (green in Fig.~\ref{fig:ball}). The flux is therefore determined entirely by the bubble geometry and is given by~\cite{Gouttenoire:2026xxx}
\be \label{eq:kernel}
    \avg{\nabla^2 v} = \frac{\mathcal{H}}{\bar\rho+\bar p} \sum_{j:\, d_j^- \le d_j\le d_j^+} \frac{3\sigma\gamma_jR_j'}{4a}\,\frac{L^2+R_j^2-d_j^2}{L^3d_j} \,,
\ee
where $d_j$ is the distance between the nucleation site of bubble $j$ and the center of the ball, $d_j^\pm \equiv |L\pm R_j|$ bound the range of $d_j$ for which wall $j$ crosses $\partial\mathcal{D}_L$, and $\sigma\gamma_j$ is the wall energy per unit area averaged over the collision times of bubble~$j$~\cite{Gouttenoire:2026xxx}. This geometric reading is exact for uncollided walls, but only approximate after collisions, since the energy of each wall segment depends on its own collision time. The Laplacian of the anisotropic stress, $\avg{\nabla^2\Pi}$, is likewise fixed by the bubble geometry, and receives contributions also from walls that do not cross the boundary~\cite{Gouttenoire:2026xxx}.

\begin{figure*}
\centering
\includegraphics[width=\textwidth]{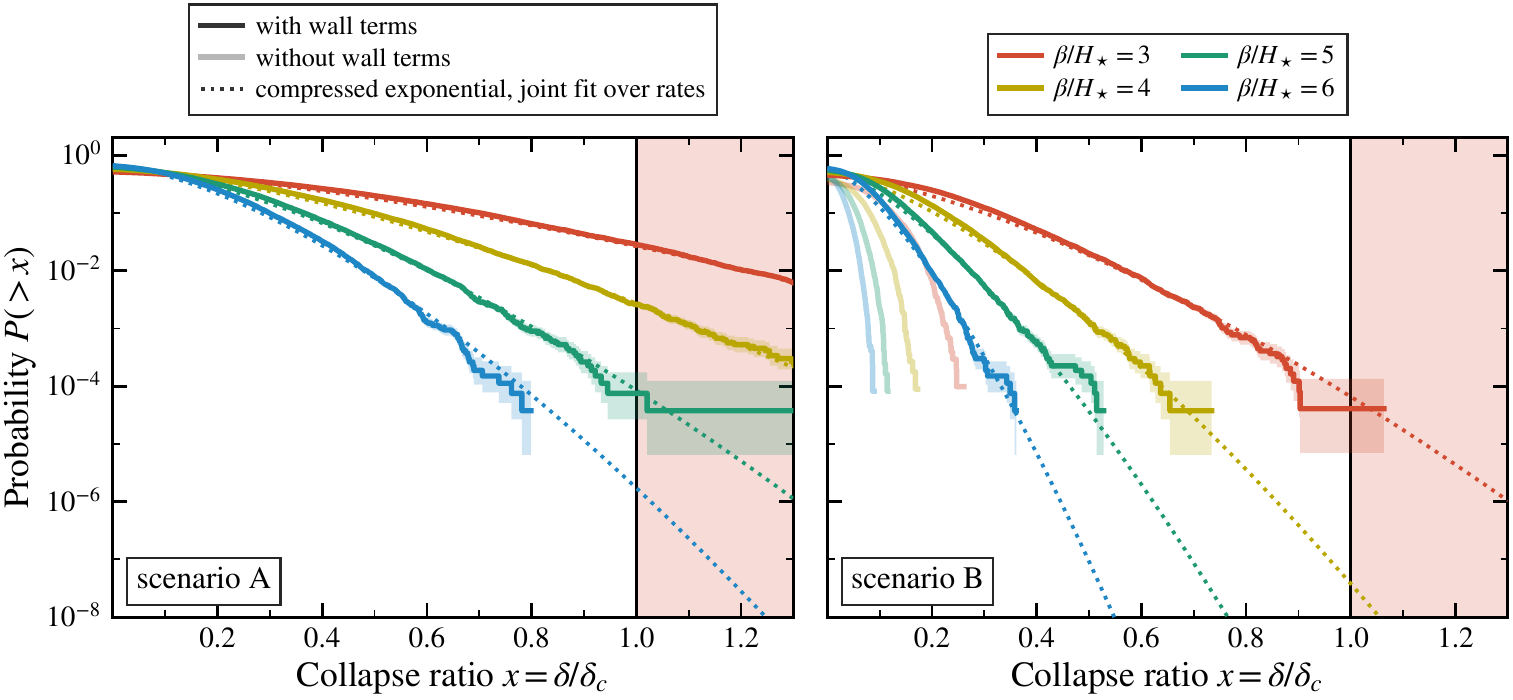}
\caption{Fraction $P(>x)$ of the histories whose collapse ratio $\delta_{L_{\rm max}}/\delta_c$ exceeds $x$, in scenarios~A (left) and~B (right), for four transition rates. Solid lines use the collapse scale and threshold of each patch, with their $1\sigma$ statistical band, and dotted lines the compressed exponential of Eq.~\eqref{eq:compressed}, fitted jointly over the rates on the $1\%$ of histories with the largest $x$. Faint lines in the right panel show a subset of the same histories evolved without the wall terms, $\avg{\nabla^2 v}^{(w)}=\avg{q}^{(w)}=\avg{\Pi}=\avg{\nabla^2\Pi}=0$ in Eqs.~\eqref{eq:Einstein}, \eqref{eq:continuity}, \eqref{eq:Euler} and~\eqref{eq:fluidflux}, so that the fluid carries all of the momentum. PBHs form in the shaded region $x\geq1$.}
\label{fig:survival}
\end{figure*}

The same geometry also gives the bulk momentum $\avg{v}$, but only for uncollided walls. Once the per-bubble average over collision times of Eq.~\eqref{eq:kernel} is used, the energy budget of the ball is preserved while its momentum balance is not, so the geometric $\avg{v}$ no longer satisfies the Euler equation. Reconstructing it would require the collision time of every wall segment. We therefore evolve the bulk momentum with the Euler equation,
\be \label{eq:Euler}
    \avg{q}' + 4\mathcal{H}\avg{q} = -(\bar\rho+\bar p)\avg{\Phi}-\avg{\delta p}-\frac{2}{3}\frac{\bar\rho+\bar p}{\mathcal{H}^2}\avg{\nabla^2\Pi} \,,
\ee
where $\avg{\delta p} = \avg{\delta\rho_R}/3 - \avg{\delta\rho_V}$.

The anisotropic stress potential $\avg{\Pi}$ also follows from the bubble geometry in closed form~\cite{Gouttenoire:2026xxx}. Unlike $\avg{v}$, $\avg{\Pi}$ has no closed evolution equation: the stress of free-streaming fragments obeys an infinite Boltzmann hierarchy, as for neutrinos~\cite{Kodama:1984ziu,Ma:1995ey,Hu:1998kj}. We therefore need a model for the collided walls. If the walls turn into a perfect radiation fluid, which has no anisotropic stress, the total momentum $\avg{q}$ still follows from the Euler equation~\eqref{eq:Euler}, while that of the remaining walls, $\avg{q}^{(w)}\equiv(\bar\rho+\bar p)\avg{v}^{(w)}/\mathcal{H}$, is given by the bubble geometry~\cite{Gouttenoire:2026xxx}, so the fluid carries the difference, $\avg{q}^{(f)}\equiv\avg{q}-\avg{q}^{(w)}$, where $(w)$ and $(f)$ mark the contributions of the remaining walls and of the fluid. Its only length scale is $L$, so it adds to the flux as
\be \label{eq:fluidflux}
    \avg{\nabla^2 v} = \avg{\nabla^2 v}^{(w)} - \frac{\mathcal{H}}{\bar\rho+\bar p}\,\frac{\avg{q}^{(f)}}{L^2} \,.
\ee
We bracket the fate of the collided walls between free streaming and thermalisation:
\begin{itemize}
    \item \textbf{Scenario A, free streaming.} Collided walls keep moving outward at the speed of light as thin shells, all walls contribute to $\avg{\nabla^2 v}$, $\avg{\Pi}$ and $\avg{\nabla^2\Pi}$, and there is no perfect fluid component. The collided walls form a collisionless gas of ultra-relativistic particles, the quanta of the fields that make up the walls. 
    \item \textbf{Scenario B, thermalisation.} Collided walls turn at once into fluid. Only intact walls contribute to $\avg{\nabla^2 v}^{(w)}$, $\avg{\Pi}$ and $\avg{\nabla^2\Pi}$, and the fluid carries the rest of the momentum.
\end{itemize}

Figure~\ref{fig:perturbations} shows how the two scenarios differ for one history. Until percolation, the walls are intact, and the scenarios agree. Afterwards, the fragments of scenario~A keep crossing the boundary of the ball and keep their anisotropic stress, so both source terms of Eq.~\eqref{eq:continuity} stay active and $\avg{\delta^{(C)}}$ grows past the horizon re-entry time $t_L$. In scenario~B the stress vanishes and the fluid flows out of the ball, so $\avg{\delta^{(C)}}$ stays nearly constant. Scenario~B therefore forms fewer PBHs, and we take it as our conservative baseline. For comparison we also consider the case without the wall terms, in which the wall contributions to $\avg{\nabla^2 v}$, $\avg{\Pi}$ and $\avg{\nabla^2\Pi}$ are set to zero, so that $\avg{\Phi}=\avg{\Psi}$, and the vacuum energy is released directly into the fluid, as in the description of Ref.~\cite{Franciolini:2025ztf}. The density contrast of the history of Fig.~\ref{fig:perturbations} then turns negative and keeps decreasing (faint dashed line).

Each nucleation history, the bubbles around one patch, is sampled as follows. The first $j_c$ bubbles to reach the ball, nucleated inside or outside it, are tracked individually, with arrival times and nucleation distances drawn from Poisson statistics. The many later bubbles arrive at nearly fixed times and are replaced by their ensemble average~\cite{Lewicki:2024ghw,Gouttenoire:2026xxx}. For each history we integrate Eqs.~\eqref{eq:Einstein}, \eqref{eq:continuity} and \eqref{eq:Euler} on a ladder of radii $L$ with the code \href{https://github.com/Ptoczek/deltaPT3.0}{\faGithub\;deltaPT\,3.0}.

\vspace{4pt}\noindent{\textbf{PBH formation.}} A patch collapses at horizon re-entry if gravity overcomes the pressure of the plasma, a criterion stated on the compaction function $\mathcal{C}$~\cite{Shibata:1999zs}. Our perturbation equations give its linear part, $\mathcal{C}_{\rm lin} = (r\mathcal{H})^2\,\delta^{(C)}_r$, with $\delta^{(C)}_r$ the comoving density contrast averaged within radius $r$. For a ball of radius $L$ at its horizon crossing $t_L$, where $L\mathcal{H}(t_L)=1$, the linear compaction is therefore $\delta_L\equiv\avg{\delta^{(C)}}(t_L)$. On super-horizon scales the gradient expansion gives the full compaction~\cite{Harada:2015yda,Kawasaki:2019mbl,Young:2019yug,DeLuca:2019qsy},
\be \label{eq:compaction}
    \mathcal{C}_L = \delta_L-\frac{\delta_L^2}{4f}\,,
\ee
where $f=2/3$ is the maximal compaction of a radiation fluid.

Collapse is decided at the peak of the compaction, against a threshold set by the shape of the overdensity: broad profiles collapse more easily than sharp ones, whose steeper pressure gradients resist~\cite{Musco:2018rwt,Escriva:2019phb,Musco:2020jjb,Escriva:2020tak}. Previous works on PBH formation in phase transitions used one scale and one threshold for all patches~\cite{Lewicki:2024ghw,Franciolini:2025ztf}. We instead give each patch its own collapse scale $L_{\max}$, which maximizes $\mathcal{C}_L$, and its own threshold~\cite{Escriva:2019phb}
\be \label{eq:threshold}
    \mathcal{C}_c(\mathcal{Q})=\frac{4}{15}\,\frac{e^{-1/\mathcal{Q}}\,\mathcal{Q}^{1-5/(2\mathcal{Q})}}{\Gamma\big(\frac{5}{2\mathcal{Q}}\big)-\Gamma\big(\frac{5}{2\mathcal{Q}},\frac{1}{\mathcal{Q}}\big)}\,, \quad 
    \mathcal{Q} \equiv -\frac{L_{\max}^2\,\mathcal{C}''_{L_{\max}}}{4\,\mathcal{C}_{L_{\max}}} \,,
\ee
where primes are derivatives with respect to $L$ at $t_{L_{\max}}$ and $\Gamma(a,z)$ is the upper incomplete gamma function. The threshold runs from $\mathcal{C}_c = 2/5$ for broad profiles ($\mathcal{Q}\to0$) to $\mathcal{C}_c = 2/3$ for peaked ones ($\mathcal{Q}\to\infty$). Inverting Eq.~\eqref{eq:compaction} gives the linear threshold $\delta_c=2f\big[1-\sqrt{1-\mathcal{C}_c/f}\,\big]$, and a patch forms a PBH if its collapse ratio $x \equiv \delta_{L_{\max}}/\delta_c$ exceeds one.

Equation~\eqref{eq:threshold} is calibrated on a radiation fluid, whereas the collisionless gas of scenario~A carries no sound waves. Its anisotropic stress should change the threshold~\cite{Musco:2021sva}, since a medium that resists compression more has a higher one~\cite{Harada:2013epa}, but by how much depends on the stress the patches carry at re-entry and requires a dedicated study. We use Eqs.~\eqref{eq:compaction} and~\eqref{eq:threshold} in both scenarios, which overestimates the PBH abundance in scenario~A.

\begin{figure}
\centering
\includegraphics[width=0.48\textwidth]{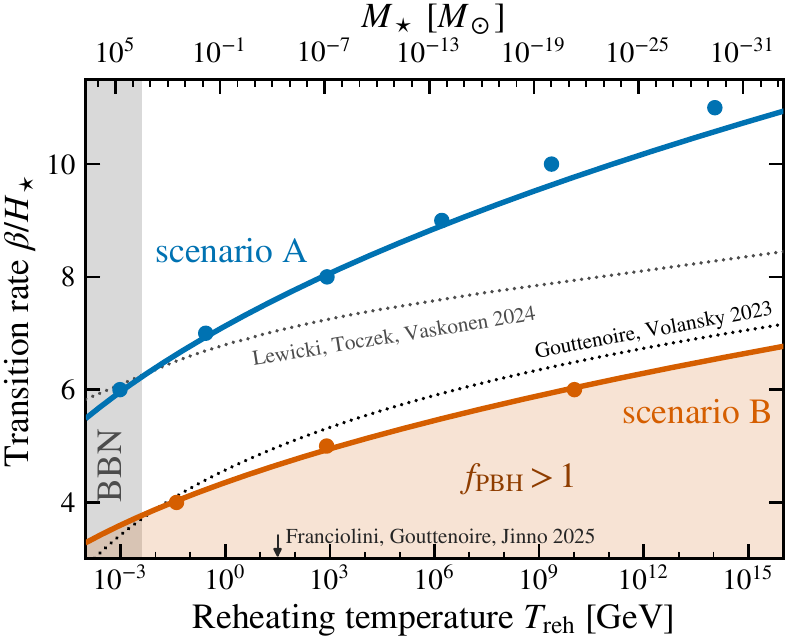}
\caption{Reheating temperature above which PBHs exceed the dark matter, $f_{\rm PBH}>1$, in scenarios~B (orange, region $f_{\rm PBH}>1$ shaded) and~A (blue). Points are our numerical results, and lines show the fit of Eq.~\eqref{eq:beta_pbh_fit}. Dotted lines are the earlier results of Refs.~\cite{Gouttenoire:2023naa} (black) and~\cite{Lewicki:2024ghw} (grey), and the arrow marks that of Ref.~\cite{Franciolini:2025ztf}, below the panel. The grey band is excluded by Big Bang nucleosynthesis, and the top axis gives the horizon mass $M_\star$ of Eq.~\eqref{eq:mass}, which the PBH mass follows up to a factor of order one. Ref.~\cite{Gouttenoire:2026xxx} gives the uncertainty from the continuation of the tail.}
\label{fig:bound}
\end{figure}


\vspace{4pt}\noindent{\textbf{PBH abundance.}}
Near threshold, collapse is a critical phenomenon~\cite{Choptuik:1992jv}, and the PBH mass follows the scaling law~\cite{Evans:1994pj,Niemeyer:1997mt,Musco:2008hv}
\be \label{eq:critical}
    M = \mathcal{K}\,M_{L_{\max}} \big(\mathcal{C}_{L_{\max}} \!- \mathcal{C}_c\big)^{\gamma_{\rm c}} \,,\quad M_{L_{\max}} \equiv \frac{4\pi M_{\rm P}^2}{H(t_{L_{\max}})} ,
\ee
with $\mathcal{K}\simeq3$ and $\gamma_{\rm c}\simeq0.36$, calibrated on the non-linear compaction of Eq.~\eqref{eq:compaction}. The mass fraction collapsing into PBHs is the average over nucleation histories $\beta_{\rm PBH}\equiv\langle(M/M_{L_{\max}})\,\Theta(\Delta)\rangle$, with $\Delta\equiv\mathcal{C}_{L_{\max}}-\mathcal{C}_c$ the distance of each history to its threshold. We evaluate it from the fraction $P(>x)$ of histories whose collapse ratio exceeds $x$, pooled over the collapse scales, and replace $\delta_c$ by its mean $\bar\delta_c$ over the $5\%$ of histories with the largest $x$,
\bea \label{eq:beta}
    &\beta_{\rm PBH} \simeq \mathcal{K} \gamma_{\rm c} \bar\delta_c \int_1^{x_f}\!\td x \Bigl[1-\frac{\bar\delta_c\,x}{2f}\Bigr]\Delta(x)^{\gamma_{\rm c}-1}\,P(>x) \,, \\ 
    &\Delta(x) \simeq \bar\delta_c\,(x-1)\Bigl[1-\frac{\bar\delta_c\,(x+1)}{4f}\Bigr] \,,
\eea
with $x_f\equiv2f/\bar\delta_c$, where $\Delta$ is largest.

Figure~\ref{fig:survival} shows $P(>x)$, measured on about $2.5\times10^4$ histories per rate. Patches reach their own threshold in scenario~A for $\beta/H_\star\leq4$, a few at $\beta/H_\star=5$, and one in scenario~B at $\beta/H_\star=3$. Elsewhere the tail must be continued to $x=1$. We fit it with a compressed exponential whose prefactor is the measured $P(>0)$,
\be \label{eq:compressed}
    P(>x) = P(>0)\,e^{-(x/x_0)^c} \,,
\ee
on the $1\%$ of histories with the largest $x$ and jointly over the rates, with an exponent $c$ linear in $\beta/H_\star$ and a scale $x_0$ fitted at each rate~\cite{Gouttenoire:2026xxx}.

PBHs then make up a fraction $f_{\rm PBH}\equiv\Omega_{\rm PBH}/\Omega_{\rm DM}$ of the dark matter, with~\cite{Gouttenoire:2026xxx}
\be \label{eq:fPBH}
    \Omega_{\rm PBH} \simeq \frac{2.0\times10^{8}\,\xi}{h^2}\,\frac{g_\star}{g_{\star s}}\,\frac{T_{\rm reh}}{\rm GeV}\,\beta_{\rm PBH} \,,
\ee
where $T_{\rm reh}$ is the reheating temperature, $g_\star$ and $g_{\star s}$ are the relativistic and entropic degrees of freedom, and $\xi\equiv\langle[H(t_{L_{\max}})/H_\star]^{1/2}\rangle\simeq0.6$ in scenario~A and $0.7$ in scenario~B is averaged over the $1\%$ of histories with the largest $x$. The PBH mass is of the order of the horizon mass $M_\star/\xi^2$ at the collapse scale, with
\be \label{eq:mass}
    M_\star\equiv\frac{4\pi M_{\rm P}^2}{H_\star}\simeq0.05\,M_\odot\left(\frac{100}{g_\star}\right)^{1/2}\left(\frac{T_{\rm reh}}{\rm GeV}\right)^{-2}
\ee
the horizon mass at the transition.

Over $3\leq\beta/H_\star\leq8$, the mass fraction is fitted by~\cite{Gouttenoire:2026xxx}
\be \label{eq:beta_pbh_fit}
    \log_{10}\beta_{\rm PBH} \simeq -b-a\,(\beta/H_\star)^{5/2} \,,
\ee
with $(a,b)=(0.0616,\,0.66)$ in scenario~A and $(0.201,\,1.13)$ in scenario~B. Figure~\ref{fig:bound} shows the line $f_{\rm PBH}=1$, from Eqs.~\eqref{eq:fPBH} and~\eqref{eq:beta_pbh_fit}. In scenario~B, PBHs exceed the dark matter for $\beta/H_\star\lesssim4$ at any reheating temperature allowed by Big Bang nucleosynthesis, and for $\beta/H_\star\lesssim4.5$ at the GeV scale relevant to the PTA signal~\cite{NANOGrav:2023hvm,Ellis:2023oxs,Gouttenoire:2023bqy}. In scenario~A, an upper estimate, they do so for $\beta/H_\star\lesssim7$ at the GeV scale. Without the wall terms, the collapse ratio stays far below $x = 1$ at every rate (faint lines in Fig.~\ref{fig:survival}), so no appreciable PBH abundance forms, in agreement with Ref.~\cite{Franciolini:2025ztf}. Microlensing already requires $f_{\rm PBH}\ll1$ for these $\sim0.1\,M_\odot$ PBHs, Eq.~\eqref{eq:mass}, which raises these rates further~\cite{Carr:2026hot}. Scenarios~B and~A lie close to the earlier estimates of Refs.~\cite{Gouttenoire:2023naa} and~\cite{Lewicki:2024ghw}, respectively, by a coincidence explained below.

\vspace{4pt}\noindent{\textbf{Conclusions.}}
The bubble walls decide whether slow supercooled transitions form PBHs. They bring into a late patch the energy released around it, through the flux of Eq.~\eqref{eq:kernel}, so that the same nucleation histories reach much larger density contrasts with the wall terms than without them, and the tail of their distribution falls far more slowly (Fig.~\ref{fig:survival}). The other ingredients of our calculation, the anisotropic stress of the walls, the fate of the collided walls, and the collapse scale and threshold of each patch, shift the line $f_{\rm PBH}=1$ but do not decide whether PBHs form.

The earlier results follow from how the released energy is treated. Without the wall terms, the density contrast stays far below the threshold, as in Ref.~\cite{Franciolini:2025ztf}. The estimates of Refs.~\cite{Gouttenoire:2023naa,Lewicki:2024ghw} lie close to our results by a coincidence: the spatially flat gauge overestimates the density contrast at horizon crossing~\cite{Franciolini:2025ztf}, and keeping the released energy in the patch where it is released underestimates it. Lattice simulations include the walls~\cite{Zou:2025sow,Li:2026hef} but do not yet settle the question. The first finds PBHs, but compares a density contrast computed without metric perturbations with the comoving threshold, and the second, which adds linear metric perturbations, finds horizon-scale density contrasts far below threshold but notes that the rare late patches are out of reach of current simulations. Unlike in Refs.~\cite{Ai:2026zrs,Banerjee:2026tgr}, the PBHs found here form during radiation domination and need no early matter era.

Four questions remain. Two concern the walls after they collide. Their fragments thermalize at a finite rate, between the limits of scenarios~A and~B, which calls for a kinetic treatment as for massless neutrinos~\cite{Kodama:1984ziu,Ma:1995ey,Hu:1998kj} that includes the particle shells of the walls~\cite{Baldes:2024wuz}, and we average their energy over collision times, which a simulation resolving the collision of each wall segment would avoid. The other two concern the collapse. The free-streaming gas of scenario~A needs a threshold of its own~\cite{Rein:1998uf,Olabarrieta:2001wy,Akbarian:2014gna}, to be obtained from simulations in general relativity, and at fast rates the abundance rests on the continuation of the tail to that threshold, which larger samples would shorten~\cite{Gouttenoire:2026xxx}. Finally, the same perturbations induce gravitational waves at second order, whose prediction needs their full time evolution and is left to future work.

\vspace{4pt}\noindent{\textbf{Acknowledgments.}}
We thank Guillem Dom\`enech, Gabriele Franciolini, Azadeh Maleknejad, Philipp Schicho, Hardi Veerm\"ae and Mateusz Zych for useful discussions.
The work of M.L. and P.T. was supported by the Polish National Science Center grant 2023/50/E/ST2/00177. 
The work of M.L. was supported by the FNP IRA programmes: AstroCeNT (MAB/2018/7), funded from the ERDF, and Astrocent (FENG.02.01-IP.05-A015/25) co-financed by the European Union under FENG 2021–2027; and Teaming for Excellence grant Astrocent Plus (101137080) funded by the European Union with complementary national funding from the MNiSW (MNiSW/2025/DIR/811). 
The work of P.T. was supported by the Polish National Science Center grant 2024/53/N/ST2/04009 and by the Foundation for Polish Science START Award. The work of V.V. was supported by the Estonian Research Council grants TARISTU24-TK3 and TARISTU24-TK10, and the Center of Excellence program TK202 of the Estonian Ministry of Education and Research. We acknowledge the use of Claude (Anthropic) and ChatGPT (OpenAI) for assistance with code development and discussions of the physics presented in this work. We take full responsibility for the content of the paper. We also thank Anthropic for providing a discount on the Claude Team plan for scientists.

\bibliographystyle{apsrev4-1}
\bibliography{main}

@article{Gouttenoire:2026xxx,
    author = "Gouttenoire, Yann and Lewicki, Marek and Toczek, Piotr and Vaskonen, Ville",
    title = "{Linear Perturbation Theory for Cosmological First-Order Phase Transitions}",
    eprint = "2606.xxxxx",
    archivePrefix = "arXiv",
    primaryClass = "astro-ph.CO",
    year = "2026"
}

@article{Witten:1980ez,
    author = "Witten, Edward",
    title = "{Cosmological Consequences of a Light Higgs Boson}",
    reportNumber = "HUTP-80/A040",
    doi = "10.1016/0550-3213(81)90182-6",
    journal = "Nucl. Phys. B",
    volume = "177",
    pages = "477--488",
    year = "1981"
}

@article{Randall:2006py,
    author = "Randall, Lisa and Servant, Geraldine",
    title = "{Gravitational waves from warped spacetime}",
    eprint = "hep-ph/0607158",
    archivePrefix = "arXiv",
    reportNumber = "CERN-PH-TH-2006-133",
    doi = "10.1088/1126-6708/2007/05/054",
    journal = "JHEP",
    volume = "05",
    pages = "054",
    year = "2007"
}

@article{Konstandin:2011dr,
    author = "Konstandin, Thomas and Servant, Geraldine",
    title = "{Cosmological Consequences of Nearly Conformal Dynamics at the TeV scale}",
    eprint = "1104.4791",
    archivePrefix = "arXiv",
    primaryClass = "hep-ph",
    doi = "10.1088/1475-7516/2011/12/009",
    journal = "JCAP",
    volume = "12",
    pages = "009",
    year = "2011"
}

@article{Iso:2017uuu,
    author = "Iso, Satoshi and Serpico, Pasquale D. and Shimada, Kengo",
    title = "{QCD-Electroweak First-Order Phase Transition in a Supercooled Universe}",
    eprint = "1704.04955",
    archivePrefix = "arXiv",
    primaryClass = "hep-ph",
    reportNumber = "KEK-TH-1969, LAPTH-008-17",
    doi = "10.1103/PhysRevLett.119.141301",
    journal = "Phys. Rev. Lett.",
    volume = "119",
    number = "14",
    pages = "141301",
    year = "2017"
}

@article{vonHarling:2017yew,
    author = "von Harling, Benedict and Servant, Geraldine",
    title = "{QCD-induced Electroweak Phase Transition}",
    eprint = "1711.11554",
    archivePrefix = "arXiv",
    primaryClass = "hep-ph",
    reportNumber = "DESY-17-056",
    doi = "10.1007/JHEP01(2018)159",
    journal = "JHEP",
    volume = "01",
    pages = "159",
    year = "2018"
}

@article{Marzola:2017jzl,
    author = "Marzola, Luca and Racioppi, Antonio and Vaskonen, Ville",
    title = "{Phase transition and gravitational wave phenomenology of scalar conformal extensions of the Standard Model}",
    eprint = "1704.01034",
    archivePrefix = "arXiv",
    primaryClass = "hep-ph",
    doi = "10.1140/epjc/s10052-017-4996-1",
    journal = "Eur. Phys. J. C",
    volume = "77",
    number = "7",
    pages = "484",
    year = "2017"
}

@article{Marzo:2018nov,
    author = "Marzo, Carlo and Marzola, Luca and Vaskonen, Ville",
    title = "{Phase transition and vacuum stability in the classically conformal B{\textendash}L model}",
    eprint = "1811.11169",
    archivePrefix = "arXiv",
    primaryClass = "hep-ph",
    reportNumber = "KCL-PH-TH/2018-68",
    doi = "10.1140/epjc/s10052-019-7076-x",
    journal = "Eur. Phys. J. C",
    volume = "79",
    number = "7",
    pages = "601",
    year = "2019"
}

@article{Baratella:2018pxi,
    author = "Baratella, Pietro and Pomarol, Alex and Rompineve, Fabrizio",
    title = "{The Supercooled Universe}",
    eprint = "1812.06996",
    archivePrefix = "arXiv",
    primaryClass = "hep-ph",
    doi = "10.1007/JHEP03(2019)100",
    journal = "JHEP",
    volume = "03",
    pages = "100",
    year = "2019"
}

@article{Creminelli:2001th,
    author = "Creminelli, Paolo and Nicolis, Alberto and Rattazzi, Riccardo",
    title = "{Holography and the electroweak phase transition}",
    eprint = "hep-th/0107141",
    archivePrefix = "arXiv",
    reportNumber = "CERN-TH-2001-189",
    doi = "10.1088/1126-6708/2002/03/051",
    journal = "JHEP",
    volume = "03",
    pages = "051",
    year = "2002"
}

@article{Nardini:2007me,
    author = "Nardini, Germano and Quiros, Mariano and Wulzer, Andrea",
    title = "{A Confining Strong First-Order Electroweak Phase Transition}",
    eprint = "0706.3388",
    archivePrefix = "arXiv",
    primaryClass = "hep-ph",
    reportNumber = "UAB-FT-632",
    doi = "10.1088/1126-6708/2007/09/077",
    journal = "JHEP",
    volume = "09",
    pages = "077",
    year = "2007"
}

@article{Jinno:2016knw,
    author = "Jinno, Ryusuke and Takimoto, Masahiro",
    title = "{Probing a classically conformal B-L model with gravitational waves}",
    eprint = "1604.05035",
    archivePrefix = "arXiv",
    primaryClass = "hep-ph",
    reportNumber = "KEK-TH-1896",
    doi = "10.1103/PhysRevD.95.015020",
    journal = "Phys. Rev. D",
    volume = "95",
    number = "1",
    pages = "015020",
    year = "2017"
}

@article{Bruggisser:2018mrt,
    author = "Bruggisser, Sebastian and Von Harling, Benedict and Matsedonskyi, Oleksii and Servant, G{\'e}raldine",
    title = "{Electroweak Phase Transition and Baryogenesis in Composite Higgs Models}",
    eprint = "1804.07314",
    archivePrefix = "arXiv",
    primaryClass = "hep-ph",
    reportNumber = "DESY-17-229",
    doi = "10.1007/JHEP12(2018)099",
    journal = "JHEP",
    volume = "12",
    pages = "099",
    year = "2018"
}

@article{Hambye:2018qjv,
    author = "Hambye, Thomas and Strumia, Alessandro and Teresi, Daniele",
    title = "{Super-cool Dark Matter}",
    eprint = "1805.01473",
    archivePrefix = "arXiv",
    primaryClass = "hep-ph",
    reportNumber = "ULB-TH/18-06, CERN-TH-2018-110, IFUP-TH/2018, ULB-TH-18-06",
    doi = "10.1007/JHEP08(2018)188",
    journal = "JHEP",
    volume = "08",
    pages = "188",
    year = "2018"
}

@article{Prokopec:2018tnq,
    author = "Prokopec, Tomislav and Rezacek, Jonas and {\'S}wie{\.z}ewska, Bogumi{\l}a",
    title = "{Gravitational waves from conformal symmetry breaking}",
    eprint = "1809.11129",
    archivePrefix = "arXiv",
    primaryClass = "hep-ph",
    doi = "10.1088/1475-7516/2019/02/009",
    journal = "JCAP",
    volume = "02",
    pages = "009",
    year = "2019"
}

@article{Baldes:2020kam,
    author = "Baldes, Iason and Gouttenoire, Yann and Sala, Filippo",
    title = "{String Fragmentation in Supercooled Confinement and Implications for Dark Matter}",
    eprint = "2007.08440",
    archivePrefix = "arXiv",
    primaryClass = "hep-ph",
    reportNumber = "DESY-20-122",
    doi = "10.1007/JHEP04(2021)278",
    journal = "JHEP",
    volume = "04",
    pages = "278",
    year = "2021"
}

@article{Kierkla:2022odc,
    author = "Kierkla, Maciej and Karam, Alexandros and Swiezewska, Bogumila",
    title = "{Conformal model for gravitational waves and dark matter: a status update}",
    eprint = "2210.07075",
    archivePrefix = "arXiv",
    primaryClass = "astro-ph.CO",
    doi = "10.1007/JHEP03(2023)007",
    journal = "JHEP",
    volume = "03",
    pages = "007",
    year = "2023"
}

@article{Lewicki:2023mik,
    author = {Lewicki, Marek and M{\"u}{\"u}rsepp, Kristjan and Pata, Joosep and Vasar, Martin and Vaskonen, Ville and Veerm{\"a}e, Hardi},
    title = "{Dynamics of false vacuum bubbles with trapped particles}",
    eprint = "2305.07702",
    archivePrefix = "arXiv",
    primaryClass = "hep-ph",
    doi = "10.1103/PhysRevD.108.036023",
    journal = "Phys. Rev. D",
    volume = "108",
    number = "3",
    pages = "036023",
    year = "2023"
}

@article{Shibata:1999zs,
    author = "Shibata, Masaru and Sasaki, Misao",
    title = "{Black hole formation in the Friedmann universe: Formulation and computation in numerical relativity}",
    eprint = "gr-qc/9905064",
    archivePrefix = "arXiv",
    reportNumber = "OU-TAP-93",
    doi = "10.1103/PhysRevD.60.084002",
    journal = "Phys. Rev. D",
    volume = "60",
    pages = "084002",
    year = "1999"
}

@article{Musco:2020jjb,
    author = "Musco, Ilia and De Luca, Valerio and Franciolini, Gabriele and Riotto, Antonio",
    title = "{Threshold for primordial black holes. II. A simple analytic prescription}",
    eprint = "2011.03014",
    archivePrefix = "arXiv",
    primaryClass = "astro-ph.CO",
    doi = "10.1103/PhysRevD.103.063538",
    journal = "Phys. Rev. D",
    volume = "103",
    number = "6",
    pages = "063538",
    year = "2021"
}

@article{Harada:2013epa,
    author = "Harada, Tomohiro and Yoo, Chul-Moon and Kohri, Kazunori",
    title = "{Threshold of primordial black hole formation}",
    eprint = "1309.4201",
    archivePrefix = "arXiv",
    primaryClass = "astro-ph.CO",
    reportNumber = "RUP-13-9, KEK-COSMO-129, KEK-TH-1668",
    doi = "10.1103/PhysRevD.88.084051",
    journal = "Phys. Rev. D",
    volume = "88",
    number = "8",
    pages = "084051",
    year = "2013",
    note = "[Erratum: Phys.Rev.D 89, 029903 (2014)]"
}

@article{Escriva:2020tak,
    author = "Escriv{\`a}, Albert and Germani, Cristiano and Sheth, Ravi K.",
    title = "{Analytical thresholds for black hole formation in general cosmological backgrounds}",
    eprint = "2007.05564",
    archivePrefix = "arXiv",
    primaryClass = "gr-qc",
    reportNumber = "ICCUB-20-016",
    doi = "10.1088/1475-7516/2021/01/030",
    journal = "JCAP",
    volume = "01",
    pages = "030",
    year = "2021"
}

@article{Carr:2026hot,
    author = {Carr, Bernard and Iovino, Antonio J. and Perna, Gabriele and Vaskonen, Ville and Veerm{\"a}e, Hardi},
    title = "{Primordial black holes: constraints, potential evidence and prospects}",
    eprint = "2601.06024",
    archivePrefix = "arXiv",
    primaryClass = "astro-ph.CO",
    doi = "10.1007/s40766-026-00080-z",
    journal = "Riv. Nuovo Cim.",
    volume = "49",
    number = "5",
    pages = "225--274",
    year = "2026"
}

@article{Musco:2018rwt,
    author = "Musco, Ilia",
    title = "{Threshold for primordial black holes: Dependence on the shape of the cosmological perturbations}",
    eprint = "1809.02127",
    archivePrefix = "arXiv",
    primaryClass = "gr-qc",
    doi = "10.1103/PhysRevD.100.123524",
    journal = "Phys. Rev. D",
    volume = "100",
    number = "12",
    pages = "123524",
    year = "2019"
}

@article{Choptuik:1992jv,
    author = "Choptuik, Matthew W.",
    title = "{Universality and scaling in gravitational collapse of a massless scalar field}",
    reportNumber = "FPRINT-92-33",
    doi = "10.1103/PhysRevLett.70.9",
    journal = "Phys. Rev. Lett.",
    volume = "70",
    pages = "9--12",
    year = "1993"
}

@article{Niemeyer:1997mt,
    author = "Niemeyer, Jens C. and Jedamzik, K.",
    title = "{Near-critical gravitational collapse and the initial mass function of primordial black holes}",
    eprint = "astro-ph/9709072",
    archivePrefix = "arXiv",
    doi = "10.1103/PhysRevLett.80.5481",
    journal = "Phys. Rev. Lett.",
    volume = "80",
    pages = "5481--5484",
    year = "1998"
}

@article{Lewicki:2024ghw,
    author = "Lewicki, Marek and Toczek, Piotr and Vaskonen, Ville",
    title = "{Black Holes and Gravitational Waves from Slow First-Order Phase Transitions}",
    eprint = "2402.04158",
    archivePrefix = "arXiv",
    primaryClass = "astro-ph.CO",
    doi = "10.1103/PhysRevLett.133.221003",
    journal = "Phys. Rev. Lett.",
    volume = "133",
    number = "22",
    pages = "221003",
    year = "2024"
}

@article{Ellis:2023oxs,
    author = {Ellis, John and Fairbairn, Malcolm and Franciolini, Gabriele and H{\"u}tsi, Gert and Iovino, Antonio and Lewicki, Marek and Raidal, Martti and Urrutia, Juan and Vaskonen, Ville and Veerm{\"a}e, Hardi},
    title = "{What is the source of the PTA GW signal?}",
    eprint = "2308.08546",
    archivePrefix = "arXiv",
    primaryClass = "astro-ph.CO",
    reportNumber = "KCL-PH-TH/2023-43, CERN-TH-2023-153, AION-REPORT/2023-08",
    doi = "10.1103/PhysRevD.109.023522",
    journal = "Phys. Rev. D",
    volume = "109",
    number = "2",
    pages = "023522",
    year = "2024"
}

@article{Gouttenoire:2023naa,
    author = "Gouttenoire, Yann and Volansky, Tomer",
    title = "{Primordial black holes from supercooled phase transitions}",
    eprint = "2305.04942",
    archivePrefix = "arXiv",
    primaryClass = "hep-ph",
    doi = "10.1103/PhysRevD.110.043514",
    journal = "Phys. Rev. D",
    volume = "110",
    number = "4",
    pages = "043514",
    year = "2024"
}

@article{Lewicki:2023ioy,
    author = "Lewicki, Marek and Toczek, Piotr and Vaskonen, Ville",
    title = "{Primordial black holes from strong first-order phase transitions}",
    eprint = "2305.04924",
    archivePrefix = "arXiv",
    primaryClass = "astro-ph.CO",
    doi = "10.1007/JHEP09(2023)092",
    journal = "JHEP",
    volume = "09",
    pages = "092",
    year = "2023"
}

@article{Guth:1981uk,
    author = "Guth, Alan H. and Weinberg, Erick J.",
    title = "{Cosmological Consequences of a First Order Phase Transition in the SU(5) Grand Unified Model}",
    reportNumber = "CU-TP-183",
    doi = "10.1103/PhysRevD.23.876",
    journal = "Phys. Rev. D",
    volume = "23",
    pages = "876",
    year = "1981"
}

@article{Goncalves:2024vkj,
    author = "Gon{\c{c}}alves, Dorival and Kaladharan, Ajay and Wu, Yongcheng",
    title = "{Primordial black holes from first-order phase transition in the singlet-extended SM}",
    eprint = "2406.07622",
    archivePrefix = "arXiv",
    primaryClass = "hep-ph",
    doi = "10.1103/PhysRevD.111.035009",
    journal = "Phys. Rev. D",
    volume = "111",
    number = "3",
    pages = "035009",
    year = "2025"
}

@article{Kodama:1982sf,
    author = "Kodama, Hideo and Sasaki, Misao and Sato, Katsuhiko",
    title = "{Abundance of Primordial Holes Produced by Cosmological First Order Phase Transition}",
    reportNumber = "KUNS 642",
    doi = "10.1143/PTP.68.1979",
    journal = "Prog. Theor. Phys.",
    volume = "68",
    pages = "1979",
    year = "1982"
}

@article{Salvio:2023ynn,
    author = "Salvio, Alberto",
    title = "{Supercooling in Radiative Symmetry Breaking: Theory Extensions, Gravitational Wave Detection and Primordial Black Holes}",
    eprint = "2307.04694",
    archivePrefix = "arXiv",
    primaryClass = "hep-ph",
    doi = "10.1088/1475-7516/2023/12/046",
    journal = "JCAP",
    volume = "12",
    pages = "046",
    year = "2023"
}

@article{Franciolini:2025ztf,
    author = "Franciolini, Gabriele and Gouttenoire, Yann and Jinno, Ryusuke",
    title = "{Curvature Perturbations from First-Order Phase Transitions: Implications to Black Holes and Gravitational Waves}",
    eprint = "2503.01962",
    archivePrefix = "arXiv",
    primaryClass = "hep-ph",
    reportNumber = "CERN-TH-2025-044, KOBE-COSMO-25-05",
    doi = "10.1103/tfcx-kzqx",
    journal = "Phys. Rev. Lett.",
    volume = "136",
    number = "17",
    pages = "171404",
    year = "2026"
}

@article{Kanemura:2024pae,
    author = "Kanemura, Shinya and Tanaka, Masanori and Xie, Ke-Pan",
    title = "{Primordial black holes from slow phase transitions: a model-building perspective}",
    eprint = "2404.00646",
    archivePrefix = "arXiv",
    primaryClass = "hep-ph",
    doi = "10.1007/JHEP06(2024)036",
    journal = "JHEP",
    volume = "06",
    pages = "036",
    year = "2024"
}

@article{Balaji:2024rvo,
    author = "Balaji, Shyam and Fairbairn, Malcolm and Olea-Romacho, Maria Olalla",
    title = "{Magnetogenesis with gravitational waves and primordial black hole dark matter}",
    eprint = "2402.05179",
    archivePrefix = "arXiv",
    primaryClass = "hep-ph",
    doi = "10.1103/PhysRevD.109.075048",
    journal = "Phys. Rev. D",
    volume = "109",
    number = "7",
    pages = "075048",
    year = "2024"
}

@article{Hawking:1982ga,
    author = "Hawking, S. W. and Moss, I. G. and Stewart, J. M.",
    title = "{Bubble Collisions in the Very Early Universe}",
    reportNumber = "Print-82-0180 (CAMBRIDGE)",
    doi = "10.1103/PhysRevD.26.2681",
    journal = "Phys. Rev. D",
    volume = "26",
    pages = "2681",
    year = "1982"
}

@article{Kawana:2022olo,
    author = "Kawana, Kiyoharu and Kim, TaeHun and Lu, Philip",
    title = "{PBH formation from overdensities in delayed vacuum transitions}",
    eprint = "2212.14037",
    archivePrefix = "arXiv",
    primaryClass = "astro-ph.CO",
    doi = "10.1103/PhysRevD.108.103531",
    journal = "Phys. Rev. D",
    volume = "108",
    number = "10",
    pages = "103531",
    year = "2023"
}

@article{Baldes:2023rqv,
    author = "Baldes, Iason and Olea-Romacho, Mar{\'\i}a Olalla",
    title = "{Primordial black holes as dark matter: interferometric tests of phase transition origin}",
    eprint = "2307.11639",
    archivePrefix = "arXiv",
    primaryClass = "hep-ph",
    doi = "10.1007/JHEP01(2024)133",
    journal = "JHEP",
    volume = "01",
    pages = "133",
    year = "2024"
}

@article{Liu:2021svg,
    author = "Liu, Jing and Bian, Ligong and Cai, Rong-Gen and Guo, Zong-Kuan and Wang, Shao-Jiang",
    title = "{Primordial black hole production during first-order phase transitions}",
    eprint = "2106.05637",
    archivePrefix = "arXiv",
    primaryClass = "astro-ph.CO",
    doi = "10.1103/PhysRevD.105.L021303",
    journal = "Phys. Rev. D",
    volume = "105",
    number = "2",
    pages = "L021303",
    year = "2022"
}

@article{Ellis:2019oqb,
    author = "Ellis, John and Lewicki, Marek and No, Jos{\'e} Miguel and Vaskonen, Ville",
    title = "{Gravitational wave energy budget in strongly supercooled phase transitions}",
    eprint = "1903.09642",
    archivePrefix = "arXiv",
    primaryClass = "hep-ph",
    reportNumber = "KCL-PH-TH/2019-32, CERN-TH-2019-032, IFT-UAM/CSIC-19-32",
    doi = "10.1088/1475-7516/2019/06/024",
    journal = "JCAP",
    volume = "06",
    pages = "024",
    year = "2019"
}

@article{Gouttenoire:2021kjv,
    author = "Gouttenoire, Yann and Jinno, Ryusuke and Sala, Filippo",
    title = "{Friction pressure on relativistic bubble walls}",
    eprint = "2112.07686",
    archivePrefix = "arXiv",
    primaryClass = "hep-ph",
    reportNumber = "DESY-21-147, IFT-UAM/CSIC-21-146",
    doi = "10.1007/JHEP05(2022)004",
    journal = "JHEP",
    volume = "05",
    pages = "004",
    year = "2022"
}

@article{Ellis:2020nnr,
    author = "Ellis, John and Lewicki, Marek and Vaskonen, Ville",
    title = "{Updated predictions for gravitational waves produced in a strongly supercooled phase transition}",
    eprint = "2007.15586",
    archivePrefix = "arXiv",
    primaryClass = "astro-ph.CO",
    reportNumber = "KCL-PH-TH/2020-40, CERN-TH-2020-129",
    doi = "10.1088/1475-7516/2020/11/020",
    journal = "JCAP",
    volume = "11",
    pages = "020",
    year = "2020"
}

@article{Bodeker:2009qy,
    author = "Bodeker, Dietrich and Moore, Guy D.",
    title = "{Can electroweak bubble walls run away?}",
    eprint = "0903.4099",
    archivePrefix = "arXiv",
    primaryClass = "hep-ph",
    doi = "10.1088/1475-7516/2009/05/009",
    journal = "JCAP",
    volume = "05",
    pages = "009",
    year = "2009"
}

@article{Bodeker:2017cim,
    author = "Bodeker, Dietrich and Moore, Guy D.",
    title = "{Electroweak Bubble Wall Speed Limit}",
    eprint = "1703.08215",
    archivePrefix = "arXiv",
    primaryClass = "hep-ph",
    doi = "10.1088/1475-7516/2017/05/025",
    journal = "JCAP",
    volume = "05",
    pages = "025",
    year = "2017"
}

@article{Megevand:2023nin,
    author = "M{\'e}gevand, Ariel and Membiela, Federico Agust{\'\i}n",
    title = "{Thin and thick bubble walls. Part I. Vacuum phase transitions}",
    eprint = "2302.13349",
    archivePrefix = "arXiv",
    primaryClass = "gr-qc",
    doi = "10.1088/1475-7516/2023/06/007",
    journal = "JCAP",
    volume = "06",
    pages = "007",
    year = "2023"
}

@article{Megevand:2025bip,
    author = "M{\'e}gevand, Ariel and Membiela, Federico Agust{\'\i}n",
    title = "{Thin and thick bubble walls. Part III. Wall energy}",
    eprint = "2501.05612",
    archivePrefix = "arXiv",
    primaryClass = "gr-qc",
    doi = "10.1088/1475-7516/2025/05/076",
    journal = "JCAP",
    volume = "05",
    pages = "076",
    year = "2025"
}

@article{Escriva:2019phb,
    author = "Escriv{\`a}, Albert and Germani, Cristiano and Sheth, Ravi K.",
    title = "{Universal threshold for primordial black hole formation}",
    eprint = "1907.13311",
    archivePrefix = "arXiv",
    primaryClass = "gr-qc",
    reportNumber = "ICC-19-013",
    doi = "10.1103/PhysRevD.101.044022",
    journal = "Phys. Rev. D",
    volume = "101",
    number = "4",
    pages = "044022",
    year = "2020"
}

@article{Young:2019yug,
    author = "Young, Sam and Musco, Ilia and Byrnes, Christian T.",
    title = "{Primordial black hole formation and abundance: contribution from the non-linear relation between the density and curvature perturbation}",
    eprint = "1904.00984",
    archivePrefix = "arXiv",
    primaryClass = "astro-ph.CO",
    doi = "10.1088/1475-7516/2019/11/012",
    journal = "JCAP",
    volume = "11",
    pages = "012",
    year = "2019"
}

@article{DeLuca:2019qsy,
    author = {De Luca, V. and Franciolini, G. and Kehagias, A. and Peloso, M. and Riotto, A. and {\"U}nal, C.},
    title = "{The Ineludible non-Gaussianity of the Primordial Black Hole Abundance}",
    eprint = "1904.00970",
    archivePrefix = "arXiv",
    primaryClass = "astro-ph.CO",
    doi = "10.1088/1475-7516/2019/07/048",
    journal = "JCAP",
    volume = "07",
    pages = "048",
    year = "2019"
}

@article{Kawasaki:2019mbl,
    author = "Kawasaki, Masahiro and Nakatsuka, Hiromasa",
    title = "{Effect of nonlinearity between density and curvature perturbations on the primordial black hole formation}",
    eprint = "1903.02994",
    archivePrefix = "arXiv",
    primaryClass = "astro-ph.CO",
    reportNumber = "IPMU19-0029",
    doi = "10.1103/PhysRevD.99.123501",
    journal = "Phys. Rev. D",
    volume = "99",
    number = "12",
    pages = "123501",
    year = "2019"
}

@article{Harada:2015yda,
    author = "Harada, Tomohiro and Yoo, Chul-Moon and Nakama, Tomohiro and Koga, Yasutaka",
    title = "{Cosmological long-wavelength solutions and primordial black hole formation}",
    eprint = "1503.03934",
    archivePrefix = "arXiv",
    primaryClass = "gr-qc",
    reportNumber = "RUP-15-5, RESCEU-4-15",
    doi = "10.1103/PhysRevD.91.084057",
    journal = "Phys. Rev. D",
    volume = "91",
    number = "8",
    pages = "084057",
    year = "2015"
}

@article{Evans:1994pj,
    author = "Evans, Charles R. and Coleman, Jason S.",
    title = "{Observation of critical phenomena and selfsimilarity in the gravitational collapse of radiation fluid}",
    eprint = "gr-qc/9402041",
    archivePrefix = "arXiv",
    reportNumber = "TAR-039-UNC",
    doi = "10.1103/PhysRevLett.72.1782",
    journal = "Phys. Rev. Lett.",
    volume = "72",
    pages = "1782--1785",
    year = "1994"
}

@article{Musco:2008hv,
    author = "Musco, Ilia and Miller, John C. and Polnarev, Alexander G.",
    title = "{Primordial black hole formation in the radiative era: Investigation of the critical nature of the collapse}",
    eprint = "0811.1452",
    archivePrefix = "arXiv",
    primaryClass = "gr-qc",
    doi = "10.1088/0264-9381/26/23/235001",
    journal = "Class. Quant. Grav.",
    volume = "26",
    pages = "235001",
    year = "2009"
}

@article{Ma:1995ey,
    author = "Ma, Chung-Pei and Bertschinger, Edmund",
    title = "{Cosmological perturbation theory in the synchronous and conformal Newtonian gauges}",
    eprint = "astro-ph/9506072",
    archivePrefix = "arXiv",
    doi = "10.1086/176550",
    journal = "Astrophys. J.",
    volume = "455",
    pages = "7--25",
    year = "1995"
}

@article{Hu:1998kj,
    author = "Hu, Wayne",
    title = "{Structure formation with generalized dark matter}",
    eprint = "astro-ph/9801234",
    archivePrefix = "arXiv",
    reportNumber = "IASSNS-AST-98-5",
    doi = "10.1086/306274",
    journal = "Astrophys. J.",
    volume = "506",
    pages = "485--494",
    year = "1998"
}

@article{Kodama:1984ziu,
    author = "Kodama, Hideo and Sasaki, Misao",
    title = "{Cosmological Perturbation Theory}",
    doi = "10.1143/PTPS.78.1",
    journal = "Prog. Theor. Phys. Suppl.",
    volume = "78",
    pages = "1--166",
    year = "1984"
}

@article{Gouttenoire:2023bqy,
    author = "Gouttenoire, Yann",
    title = "{First-Order Phase Transition Interpretation of Pulsar Timing Array Signal Is Consistent with Solar-Mass Black Holes}",
    eprint = "2307.04239",
    archivePrefix = "arXiv",
    primaryClass = "hep-ph",
    doi = "10.1103/PhysRevLett.131.171404",
    journal = "Phys. Rev. Lett.",
    volume = "131",
    number = "17",
    pages = "171404",
    year = "2023"
}

@article{Hashino:2021qoq,
    author = "Hashino, Katsuya and Kanemura, Shinya and Takahashi, Tomo",
    title = "{Primordial black holes as a probe of strongly first-order electroweak phase transition}",
    eprint = "2111.13099",
    archivePrefix = "arXiv",
    primaryClass = "hep-ph",
    reportNumber = "OU-HET-1123",
    doi = "10.1016/j.physletb.2022.137261",
    journal = "Phys. Lett. B",
    volume = "833",
    pages = "137261",
    year = "2022"
}

@article{Wang:2026zvz,
    author = "Wang, Xiao and Bal{\'a}zs, Csaba and Ding, Ran and Tian, Chi",
    title = "{How large are curvature perturbations from slow first-order phase transitions? A gauge-invariant analysis}",
    eprint = "2601.14412",
    archivePrefix = "arXiv",
    primaryClass = "hep-ph",
    doi = "10.1103/y9ks-n9sv",
    journal = "Phys. Rev. D",
    volume = "113",
    number = "12",
    pages = "123026",
    year = "2026"
}

@article{Kierkla:2025vwp,
    author = "Kierkla, Maciej and Ramberg, Nicklas and Schicho, Philipp and Schmitt, Daniel",
    title = "{Thermodynamical uncertainties for primordial black holes from cosmological phase transitions}",
    eprint = "2506.15496",
    archivePrefix = "arXiv",
    primaryClass = "hep-ph",
    reportNumber = "SISSA 07/2025/FISI",
    doi = "10.1103/nj27-ltyg",
    journal = "Phys. Rev. D",
    volume = "113",
    number = "9",
    pages = "095024",
    year = "2026"
}

@article{Li:2026hef,
    author = "Li, Yuan-Jie and Liu, Jing and Ning, Zhuan and Zeng, Xiang-Xi and Guo, Zong-Kuan",
    title = "{Scalar Perturbations and Induced Gravitational Waves from First-Order Phase Transitions in Lattice Simulations}",
    eprint = "2610.09325",
    archivePrefix = "arXiv",
    primaryClass = "astro-ph.CO",
    month = "10",
    year = "2026"
}

@article{Ai:2026zrs,
    author = "Ai, Wen-Yuan and Xie, Ke-Pan",
    title = "{Reviving primordial black hole formation in slow first-order phase transitions}",
    eprint = "2605.11332",
    archivePrefix = "arXiv",
    primaryClass = "hep-ph",
    doi = "10.1103/djx9-rph9",
    journal = "Phys. Rev. D",
    volume = "114",
    number = "9",
    pages = "L091706",
    year = "2026"
}

@article{Banerjee:2026tgr,
    author = "Banerjee, Indra Kumar",
    title = "{Primordial Black Holes from Slow Phase Transitions with Delayed Reheating: A Peak-Theory Approach}",
    eprint = "2606.09482",
    archivePrefix = "arXiv",
    primaryClass = "hep-ph",
    month = "6",
    year = "2026"
}

@article{Flores:2024lng,
    author = "Flores, Marcos M. and Kusenko, Alexander and Sasaki, Misao",
    title = "{Revisiting formation of primordial black holes in a supercooled first-order phase transition}",
    eprint = "2402.13341",
    archivePrefix = "arXiv",
    primaryClass = "hep-ph",
    reportNumber = "IPMU23-0053, YITP-23-169",
    doi = "10.1103/PhysRevD.110.015005",
    journal = "Phys. Rev. D",
    volume = "110",
    number = "1",
    pages = "015005",
    year = "2024"
}

@article{Hashino:2025fse,
    author = "Hashino, Katsuya and Kanemura, Shinya and Takahashi, Tomo and Tanaka, Masanori and Yoo, Chul-Moon",
    title = "{Super-critical primordial black hole formation via delayed first-order electroweak phase transition}",
    eprint = "2501.11040",
    archivePrefix = "arXiv",
    primaryClass = "hep-ph",
    reportNumber = "OU-HET-1260",
    doi = "10.1088/1475-7516/2025/09/006",
    journal = "JCAP",
    volume = "09",
    pages = "006",
    year = "2025"
}

@article{Ning:2026nfs,
    author = "Ning, Zhuan and Zeng, Xiang-Xi and Cai, Rong-Gen and Wang, Shao-Jiang",
    title = "{Numerical simulations of primordial black hole formation via delayed first-order phase transitions}",
    eprint = "2601.21878",
    archivePrefix = "arXiv",
    primaryClass = "gr-qc",
    doi = "10.1088/1475-7516/2026/07/073",
    journal = "JCAP",
    volume = "07",
    pages = "073",
    year = "2026"
}

@article{Baker:2021nyl,
    author = "Baker, Michael J. and Breitbach, Moritz and Kopp, Joachim and Mittnacht, Lukas",
    title = "{Primordial black holes from first-order cosmological phase transitions}",
    eprint = "2105.07481",
    archivePrefix = "arXiv",
    primaryClass = "astro-ph.CO",
    reportNumber = "CERN-TH-2021-079, MITP-21-023",
    doi = "10.1016/j.physletb.2025.139625",
    journal = "Phys. Lett. B",
    volume = "868",
    pages = "139625",
    year = "2025"
}

@article{Kawana:2021tde,
    author = "Kawana, Kiyoharu and Xie, Ke-Pan",
    title = "{Primordial black holes from a cosmic phase transition: The collapse of Fermi-balls}",
    eprint = "2106.00111",
    archivePrefix = "arXiv",
    primaryClass = "astro-ph.CO",
    doi = "10.1016/j.physletb.2021.136791",
    journal = "Phys. Lett. B",
    volume = "824",
    pages = "136791",
    year = "2022"
}

@article{NANOGrav:2023gor,
    author = "Agazie, Gabriella and others",
    collaboration = "NANOGrav",
    title = "{The NANOGrav 15 yr Data Set: Evidence for a Gravitational-wave Background}",
    eprint = "2306.16213",
    archivePrefix = "arXiv",
    primaryClass = "astro-ph.HE",
    doi = "10.3847/2041-8213/acdac6",
    journal = "Astrophys. J. Lett.",
    volume = "951",
    number = "1",
    pages = "L8",
    year = "2023"
}

@article{NANOGrav:2023hvm,
    author = "Afzal, Adeela and others",
    collaboration = "NANOGrav",
    title = "{The NANOGrav 15 yr Data Set: Search for Signals from New Physics}",
    eprint = "2306.16219",
    archivePrefix = "arXiv",
    primaryClass = "astro-ph.HE",
    reportNumber = "FERMILAB-PUB-23-589-T",
    doi = "10.3847/2041-8213/acdc91",
    journal = "Astrophys. J. Lett.",
    volume = "951",
    number = "1",
    pages = "L11",
    year = "2023",
    note = "[Erratum: Astrophys.J.Lett. 971, L27 (2024), Erratum: Astrophys.J. 971, L27 (2024)]"
}

@article{Jung:2021mku,
    author = "Jung, Tae Hyun and Okui, Takemichi",
    title = "{Primordial black holes from bubble collisions during a first-order phase transition}",
    eprint = "2110.04271",
    archivePrefix = "arXiv",
    primaryClass = "hep-ph",
    reportNumber = "KEK-TH-2350",
    doi = "10.1103/PhysRevD.110.115014",
    journal = "Phys. Rev. D",
    volume = "110",
    number = "11",
    pages = "115014",
    year = "2024"
}

@article{Gouttenoire:2023pxh,
    author = "Gouttenoire, Yann",
    title = "{Primordial black holes from conformal Higgs}",
    eprint = "2311.13640",
    archivePrefix = "arXiv",
    primaryClass = "hep-ph",
    doi = "10.1016/j.physletb.2024.138800",
    journal = "Phys. Lett. B",
    volume = "855",
    pages = "138800",
    year = "2024"
}

@article{Conaci:2024tlc,
    author = "Conaci, Angela and Delle Rose, Luigi and Dev, P. S. Bhupal and Ghoshal, Anish",
    title = "{Slaying axion-like particles via gravitational waves and primordial black holes from supercooled phase transition}",
    eprint = "2401.09411",
    archivePrefix = "arXiv",
    primaryClass = "astro-ph.CO",
    doi = "10.1007/JHEP12(2024)196",
    journal = "JHEP",
    volume = "12",
    pages = "196",
    year = "2024"
}

\end{document}